\documentclass[
 aip,
 amsmath,amssymb,
 reprint,%
]{revtex4-1}
\usepackage[textsize=tiny]{todonotes}

\usepackage{graphicx} 
\usepackage{braket}
\usepackage[utf8]{inputenc}
\usepackage{textgreek}
\usepackage{hyperref}
\usepackage{amsmath}
\usepackage[utf8]{inputenc}
\begin{document}
\author{Timothée Devergne}
\affiliation{Unité matériaux et Transformations, Université de Lille, Lille, France}
 \affiliation{Atomistic Simulations, Italian Institute of Technology, Genova, Italy}
 
 \affiliation{Computational Statistics and Machine Learning, Italian Institute of Technology, Genova, Italy}
\author{Vladimir Kostic}%
\affiliation{%
Computational Statistics and Machine Learning, Italian Institute of Technology, Genova, Italy
}%
\affiliation{Department of Mathematics and Informatics, University of Novi Sad, Novi Sad, Serbia}

\author{Massimiliano Pontil}
\affiliation{%
Computational Statistics and Machine Learning, Italian Institute of Technology, Genova, Italy
}%
\affiliation{ AI Centre, Department of Computer Science, UCL, London, UK}
\author{Michele Parrinello}
\affiliation{Atomistic Simulations, Italian Institute of Technology, Genova, Italy}
\title{The structure factor: a bridge between theory and experiments to study crystal nucleation}

\begin{abstract} 
Crystal nucleation is a phenomenon of fundamental importance,  yet very little atomically detailed experimental information is available.  However, recent experiments on homogeneous crystal nucleation have been able to measure the time evolution of the structure factor of the system as it goes from the supercooled liquid to the equilibrium crystal structure.  In these experiments, the evolution of the structure factor is a measure of the nucleation process.  On the other hand, simulations are limited by the timescale at which nucleation occurs, and little comparison has been made with time-resolved experiments. Here, we combine enhanced sampling with an infinitesimal-generator approach based on a linear projection on a basis set to predict the evolution of the structure factor and connect it to microscopic structural changes. We underline that the peaks of the structure factor are good order parameters of the transitions and constitute a bridge between simulations and experiments. The strength of our method is rooted in the fact that it only requires static averages to recover the time evolution of experimental observables.
\end{abstract}
 \begin{figure*}
    \centering
    \includegraphics[width=\linewidth]{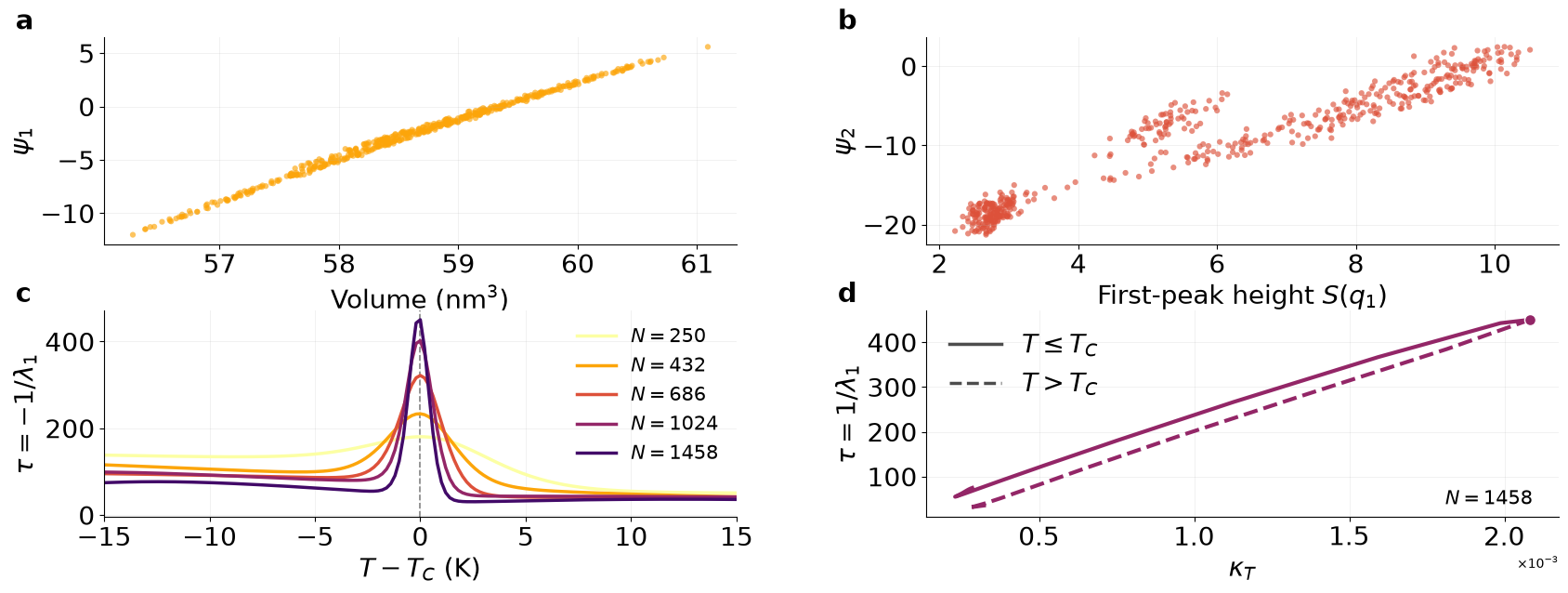}
    \caption{Dynamical properties of the system: panel a): correlation of the first dynamical mode with the volume of the system. Panel b): correlation of the second dynamical mode with the height of the 110 peak of the structure factor. Panel c): typical timescale $\tau=1/\lambda_1$ as a function of temperature for different system sizes ($N$). Panel d) typical timescale $\tau=1/\lambda_1$ as a function of compressibility ($\kappa_T$) for different temperatures; two branches can be identified: one below $T_c$ (solid line) and one above (dashed line).}
    \label{fig:figure_eigenfunction}
\end{figure*}
\maketitle
\section{Introduction}

Homogeneous crystal nucleation is a phenomenon of major relevance in a variety of fields ranging from materials science to pharmacology. However,  studying crystallization is difficult since it is a stochastic process initiated by rare fluctuations and, once started, proceeds very rapidly towards crystal formation. Furthermore, in experiments, it is difficult to prevent heterogeneous nucleation.  On the other hand, theory faces the difficulty that nucleation is a rare event that occurs on time scales that cannot be reached in standard simulations\cite{pietrucci_strategies_2017, neha_collective_2023}. In addition, finite-size effects can be significant \cite{binder_critical_1981, challa_finite-size_1986, lee_finite-size_1991, palmer_metastable_2014}. These conditions make both experiments and theory challenging.  

However, recent time-resolved diffraction experiments have made important progress. The time evolution of the structure factor   $S(q,t)$ during the nucleation process has been measured in different systems\cite{schottelius_crystal_2020, caupin_nucleation_2026, wette_colloids_2009}. The relevance of these data can hardly be overestimated since they can be directly connected to the microscopic behavior of the system. In these experiments, the main peak of the structure factor changes during nucleation (see, for instance, reference \onlinecite{schottelius_crystal_2020}). The main peak goes from being broad and low, reflecting the liquid disorder before nucleation, to a sharper and sharper Bragg-like feature whose height increases as the nucleation progresses. At the same time, the other peaks also begin to develop in an apparently sequential manner. However, this is rather deceiving, and below we will show that in reality they grow together. 

It is the purpose of this paper to compute  $S(q,t)$ from simulations and interpret its behavior using recently developed theoretical tools to assess how the measured behavior is linked to the evolution of the underlying atomistic structure. This will build a bridge between theory and experiments. 
We recall that classical nucleation theory (CNT)  describes the early stages of nucleation as resulting from a competition between the gain in energy coming from the growing crystal and the cost of forming an interface between the growing solid and yet non-solidified liquid.   These are certainly major thermodynamic forces at play, but the details of nucleation are disputed\cite{wu_nonclassical_2026,karthika_review_2016, cassar_critical_2020}. CNT is based on only one variable: the nucleus size; for liquid condensation, a recent simulation study has shown that, in order to follow the nucleation process, two variables were needed: the density and the nucleus size \cite{wu_nonclassical_2026}. Moreover, CNT is based on the number of crystalline atoms in the system. This is a quantity that can be computed during simulations, but it is hardly accessible during experiments.
In order to carry out this program and compute  $S(q,t)$  during crystallization, we make a paradigm shift.  In experiments, the system is prepared in an initial state (say, undercooled liquid) and its relaxation towards equilibrium is followed by measuring the time evolution of some physical observable. In the case of crystal nucleation, it has recently become possible to measure the system's X-ray diffraction spectrum.  To compute   $S(q,t)$, we will not perform multiple nucleation simulations,  but rather study how an initial ensemble of liquid configurations  $p_0(x)$  relaxes towards the equilibrium crystalline state distribution. This can be done using the Fokker-Planck equation. However, this equation is rather cumbersome to deal with and thus,  rather than evolving the probability distribution itself  $p(x,t) $, we evolve the density ratio  $u_t(x,t)= p_t(x)/p_{B}(x)$, where $p_{B}(x)$ is the equilibrium Boltzmann distribution.

The advantage of this approach is that the time evolution of $u_t(x)$  is described by the backward Kolmogorov equation, which can be cast in the form $u_t(x) = e^{-\mathcal{L}t}u_0(x)$ where  $\mathcal{L}$  is the infinitesimal dynamics  generator. 
This operator can be decomposed into eigenvalues  $\lambda_i$ and eigenfunctions $\psi_i(x)$, which,
once known,
allow  the expectation value of any observable
$O(x)$ at time $t$ to  be computed as:
\begin{equation}
     \int dx\, O(x)\,p_t(x) = \sum_i \langle\psi_i, O\rangle e^{-\lambda_it}\langle \psi_i, u_0\rangle
    \label{eq:observable}
\end{equation}
 where the angular brackets here and below imply an average over the Boltzmann ensemble. $\mathcal{L}$ is self-adjoint, its eigenvalues $\lambda_i$ are positive, and the $0$ eigenvalue is exactly 0, characterizing the relaxation to the Boltzmann distribution at infinite times. Thus, only the smallest $\lambda_i$'s contribute to the long-time behavior of the expectation value of $O$.   The lowest part of the spectrum can be computed by using a variational principle as discussed in references \onlinecite{devergne_biased_2024, devergne_slow_2025, kostic_langevin-informed_2026}. In these references, the  $\psi_i(x)$ were represented as feed-forward neural networks whose parameters were optimized using standard machine learning methodologies. Here we have used a Galerkin-type variational ansatz for the $\psi_i(x)$:

\begin{equation}
    \psi_i(x) = \sum_j c_{ij} \phi_j(x)= \mathbf{C_i}^T\mathbf{\phi}(x)
\end{equation}
where the $\phi_j(x)$ are expressive descriptors of the local atomic environment, $\mathbf{C_i}$ is a column vector containing the coefficients, and $\phi(x)$ is a column vector containing the descriptors for the configuration $x$. In particular, here we shall use the smooth overlap of atomic positions (SOAP) descriptors \cite{bartok_representing_2013}. In this set of descriptors, the atomic environment of atom $k$ is expanded into a spherical harmonics basis set. For each atom, we obtain a set of functions $f_{kl}$, where the $l$ index corresponds to the SOAP descriptors of atom $k$. They naturally provide rotational and translational invariance, but, to make our ansatz permutationally invariant, we write it as follows:
\begin{equation}
    \psi_i(x) = \sum_{l} c_{il} \frac{1}{N} \sum_k f_{kl}(x)= \mathbf{C_i^T}\mathbf{\phi}(x)
\end{equation}

Some previous methods have used such a linear ansatz to compute the spectrum of differential operators \cite{pillaud-vivien_kernelized_2023, klus_data-driven_2020}. Here, following the references \onlinecite{devergne_biased_2024, devergne_slow_2025} we will use the resolvent operator $(I+\mathcal{L}/\eta)^{-1}$ instead of $\mathcal{L}$ itself. We will thus look for the $C_i$ such that $\psi_i(x)$ satisfies the following eigenvalue equation:
\begin{equation}
    (I+\mathcal{L}/\eta)^{-1} \psi_i(x) = \frac{1}{1+\lambda_i/\eta} \psi_i(x)
\end{equation}
After some algebra (see SI), we obtain the following matrix eigenvalue equation:
\begin{equation}
    SC_i= \dfrac{1}{1+\lambda_i/\eta} WC_i
    \label{eq:ev}
\end{equation}

where  $\eta$ is a parameter, used in the operator $(I+\mathcal{L}/\eta)^{-1}$. $S_{ij}= \langle \phi_i, \phi_j\rangle$ and $W_{ij} = S_{ij} + \frac{1}{\beta \gamma \eta}\langle \nabla_{\textbf{u}} \phi_i, \nabla_\textbf{u}\phi_j\rangle $. Here $\nabla_{\textbf{u}}$ denotes the mass-weighted gradients, and $\gamma$ is the friction coefficient (see SI). We have also regularized the matrix $W$ with a small constant. Two remarks are in order: the first is that only Boltzmann averages are needed to compute the eigenvalues and eigenvectors of    $\mathcal{L}$; the second is that solving a generalized eigenvalue problem is computationally far more efficient than nonlinearly optimizing the loss function of references \onlinecite{devergne_biased_2024, devergne_slow_2025}. Finally, it is to be noted that equation \ref{eq:ev} is very similar to the generalized eigenvalue equation found in quantum mechanics.
 \begin{figure}[!h]
    \centering
    \includegraphics[width=\linewidth]{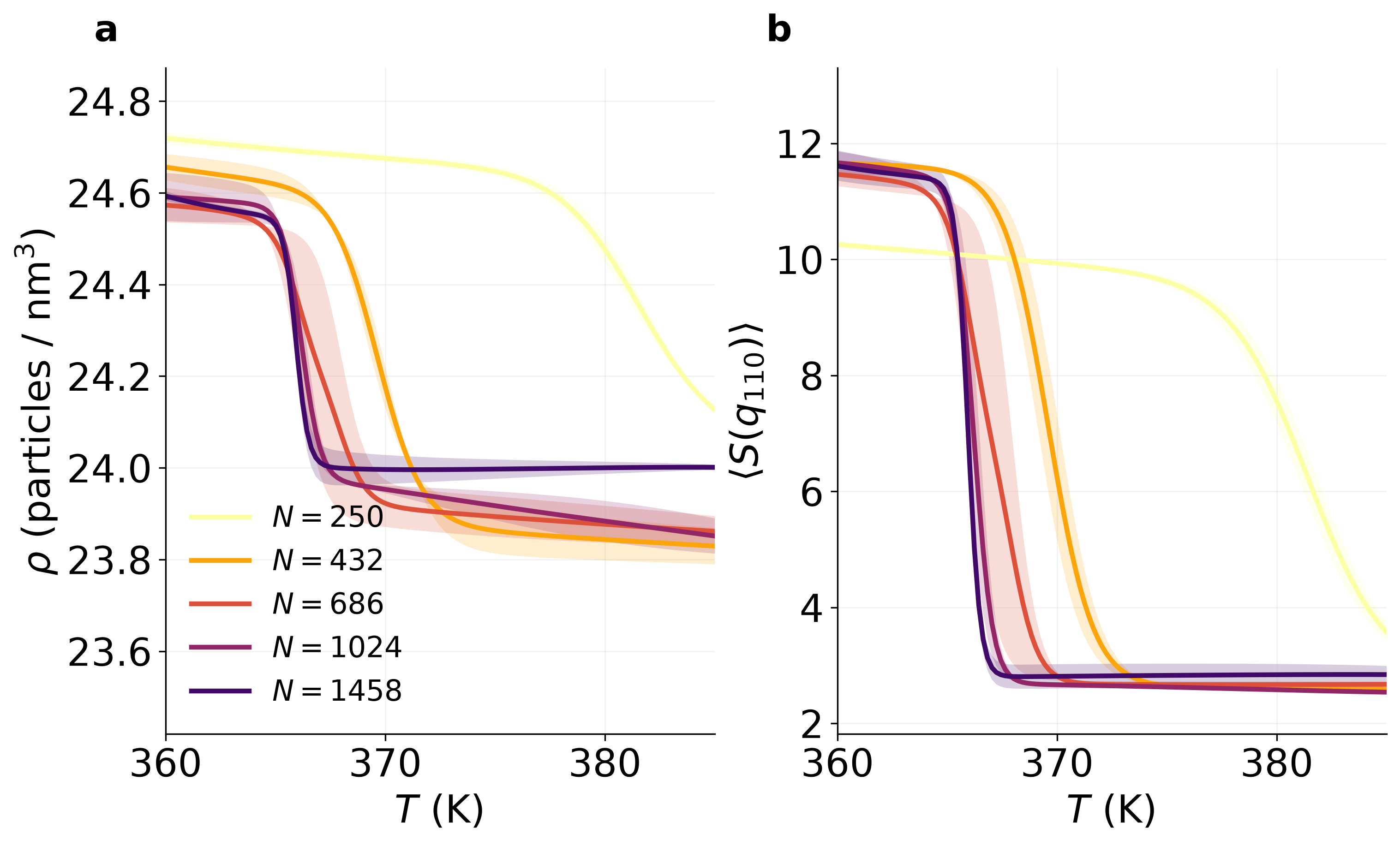}
    \caption{Panel a) Average density of the system as a function of temperature at ambient pressure for different system sizes. Panel b) Average first peak height of the structure factor as a function of temperature for different system sizes.}
    \label{fig:scaling}
\end{figure}

To be definite, we apply this approach to study the liquid-to-solid phase transition of Na.
We chose Na because it does not have competing polymorphs and its nucleation process has already been studied successfully using other methods \cite{ma_md_2026, ma_molecular_2024, piaggi_calculation_2019, invernizzi_unified_2020, piaggi_enhancing_2017}.  However,  we believe that our results have general significance.  
Since to solve equation \ref{eq:ev}, only static averages are needed, we used the multithermal-multibaric approach introduced in reference \onlinecite{invernizzi_unified_2020}, to compute the needed averages. This method was developed to sample different (P,T) conditions in a single simulation and therefore to compute expectation values for different thermodynamic conditions. We therefore combine this tool with our linear model for the infinitesimal generator. In this way, for each (P,T) condition, we can obtain the dynamical behavior of the system by just computing the weights of each frame and solving eq. \ref{eq:ev}.

Just as in the original work\cite{invernizzi_unified_2020}, we decided to use an additional bias based on a similarity measure\cite{piaggi_calculation_2019} of the neighborhood of the atoms with respect to a BCC crystal, to further enhance sampling. 
Here we report mostly the  $p=0$  results,  while a study of the p dependence of the transition will be presented in future work. Since our simulations allow easily computing properties for different conditions of pressure and temperature, we put some additional computational effort into repeating the calculation for different system sizes.

\begin{figure}
    \centering
    \includegraphics[width=0.9\linewidth]{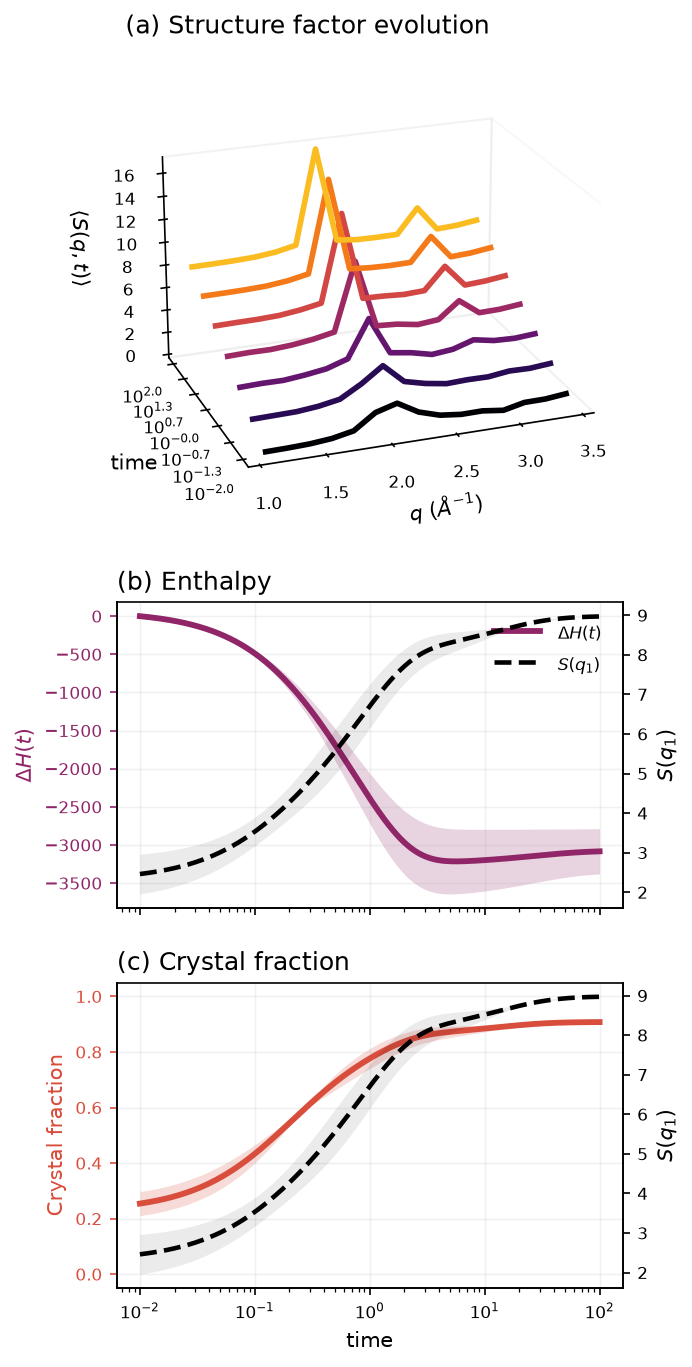}
    \caption{Panel a) Time evolution of the structure factor starting from a liquid state 2K below $T_c$.  Panel b) and c): evolution of the height of the first peak of the structure factor in comparison with other quantities such as the mean enthalpy (panel b)) and the crystal fraction of the system (panel c)) }
    \label{fig:figure3}
\end{figure}

By computing the eigenfunctions, we find that two modes dominate the long-time behavior of the system.   The slowest mode describes the volume changes  (Fig. \ref{fig:figure_eigenfunction}, panel a). The relaxation time associated with this mode, \(1/\lambda_1\), exhibits an increasingly pronounced peak with increasing system size [Fig. \ref{fig:figure_eigenfunction}(c)], allowing us to identify the melting temperature.  Finally, this timescale is correlated with the compressibility of the system (Fig. \ref{fig:figure_eigenfunction}, panel d), suggesting that this slow mode is indeed related to the emission of acoustic waves during crystallization. This volume change is also observed experimentally in different systems, including water droplets in which the system expands upon crystallization\cite{kalita_microstructure_2023}, and Indium particles in Aluminum matrices\cite{kuba_analysis_2013}. This latter study also reports the emission of an acoustic wave in the aluminum matrix. Volume was not explicitly included in our variational representation; its association with the slowest mode was identified through subsequent physical interpretation.

 The second mode is related to the nucleation progress and correlates strongly with the height of the BCC [110]structure factor peak  $S(q_{110},t)$, which can thus be seen as an order parameter of the process. See Fig. \ref{fig:figure_eigenfunction}, panel b.   This analysis shows that this peak is a natural choice for studying crystallization, and in fact it has been used in the past as a CV \cite{niu_molecular_2018, bonati_silicon_2018}.  We also note that this definition of order parameter is closely related to the standard one in which the number of atoms  $N_c$ of the largest crystal-like cluster is used.  In fact, the peak height is indeed related to    $N_c$.  However,  our analysis validates this concept microscopically, thus building a direct bridge between theory and experiment.

It is instructive to analyze the system behavior as a function of system size. To do so, we compared the evolution with temperature of the density, which is a good indicator of the transition, since the density changes upon crystallization, and that of $S(q_{110})$. We find that the results strongly depend on system size for both $\rho$ and $S(q_{110})$. We observe a sharp density jump at the melting temperature that shifts to lower temperatures with the system size. This is a clear sign of a first-order phase transition. We find that $S(q_{110})$ has the same behavior as $\rho$, confirming that the height of the first peak of the structure factor is a good order parameter. Finally, scaling laws can be applied with the system size to find the thermodynamic limit \cite{binder_critical_1981, challa_finite-size_1986}(see SI).

We now look at the time evolution of several experimental observables computed using Eq (\ref{eq:observable}). In Fig. \ref{fig:figure3}, we compare the time evolution predicted by our model for  $S(q_{110},t)$ with that of enthalpy and $N_c$. All three variables could be used to monitor the transition. However, the use of    $S(q_{[110]},t)$ is preferred since it can be experimentally measured, and its definition does not depend on simulator-defined parameters; furthermore, it is directly related to the long-range order that is being established in the new phase.

 \begin{figure}[!h]
    \centering
    \includegraphics[width=\linewidth]{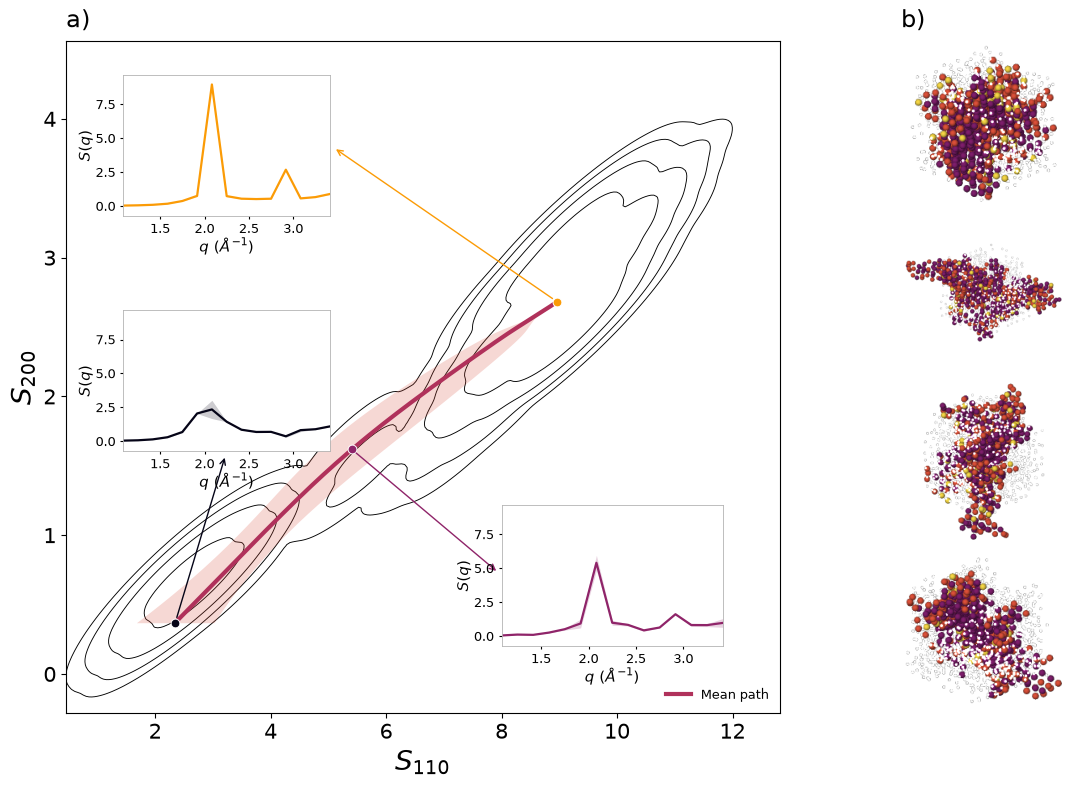}
    \caption{Panel a) Ensemble-averaged pathway in the $(S(q_{110}), S(q_{200}))$  predicted by our infinitesimal generator approach, along with the underlying free energy surface. The insets show the initial structure factor, the structure factor at the top of the free-energy surface, and the equilibrium crystal structure factor. Panel b) snapshots of clusters near the barrier region of the projected free-energy surface. }
    \label{fig:pathway}
\end{figure}

Finally, we analyze the evolution of the system starting from the liquid state towards the more stable solid phase in the plane $(S(q_{110}), S(q_{200}))$. The dynamics in this plane are actually concerted, where both peaks grow at the same time. The apparent spacing in time of the different peaks' growth is in fact deceiving. It reflects the different signal-to-noise ratio of the different peaks, which becomes poorer as the Miller index grows, thus delaying the visibility of the second peak. This is underlined by the free energy surface in Fig. \ref{fig:pathway}, but also by the predicted mean reaction pathway. From this, we can also take snapshots of simulations which have structure factors close to the ones predicted by the generator. These structures are shown in Fig. \ref{fig:pathway}. In this way, we can directly build a bridge between experiments and simulations: given a structure factor, which atomic configurations have a similar structure factor? It is to be noted that here, the obtained nuclei are not spherical. These results underscore the fact that one is dealing with a multiscale phenomenon, as to be expected in a first-order phase transition

In this work, we have stressed that the structure factor should be used as a bridge between experiments and simulations. Its peaks are to be preferred as order parameters. Finally, we stress that molecular dynamics simulations are tools to sample from the Boltzmann distribution, and that physical transformations should be viewed as the relaxation from an initial probability distribution towards equilibrium. It is this key view that allows drawing a parallel between simulations and experiments. Indeed, in experiments, one often prepares the system out of equilibrium and studies its relaxation. This is the case for the study of crystallization, but also protein folding and many other fields of physical sciences.  Finally, we would like to remark that this detailed description of the nucleation dynamics has been obtained starting with static data collected in a standard multithermal multibaric simulation, which only required, in addition, the use of a basic collective variable \cite{piaggi_calculation_2019}.

\bibliographystyle{unsrt}
\bibliography{references}

\end{document}


\title{Supporting information}
\author{Timothée Devergne}
\affiliation{Unité matériaux et Transformations, Université de Lille, Lille, France}
 \affiliation{Atomistic Simulations, Italian Institute of Technology, Genova, Italy}
 \affiliation{Computational Statistics and Machine Learning, Italian Institute of Technology, Genova, Italy}
\author{Vladimir Kostic}%
\affiliation{%
Computational Statistics and Machine Learning, Italian Institute of Technology, Genova, Italy
}%
\affiliation{Department of Mathematics and Informatics, University of Novi Sad, Novi Sad, Serbia}

\author{Massimiliano Pontil}
\affiliation{%
Computational Statistics and Machine Learning, Italian Institute of Technology, Genova, Italy
}%
\affiliation{ AI Centre, Department of Computer Science, UCL, London, UK}
\author{Michele Parrinello}
\affiliation{Atomistic Simulations, Italian Institute of Technology, Genova, Italy}
\maketitle

\subsection{OPES multi-thermal multi-baric}

To sample a phase diagram, we aim to simultaneously explore different pressure and temperature conditions. In terms of probability distributions, this corresponds to sampling the Boltzmann distributions associated with different $(P,T)$ states. To do so, we define the following target distribution:
{\small
\begin{equation}
p_{\mathrm{tg}}(x)
=
\frac{1}{N_P N_T}
\sum_{\beta_i}\sum_{P_j}
\frac{
e^{-\beta_i U(x)-\beta_i P_j V(x)}
}{
Z_{ij}
}.
\end{equation}
}
Here, $U(x)$ is the potential energy of the system and $V(x)$ its volume, $N_P$ and $N_T$ the number of pressure and temperatures in the grid. The set $(\beta_i,P_j)$ defines the grid of temperature and pressure conditions to be sampled, while $Z_{ij}$ denotes the partition function associated with state $(\beta_i,P_j)$.

From this target distribution, assuming that the simulation is performed at conditions $(\beta_0,P_0)$, a bias potential can be defined as
{\small
\begin{equation}
W(x)
=
-\frac{1}{\beta_0}
\ln\left[
\frac{p_{tg}(x)}{p_{\mathrm{eq}}(x)}
\right],
\end{equation}
}
where $p_{eq}(x)$ is the Boltzmann distribution sampled during the simulation. This leads to
{\small
\begin{align}
W(x)
&=
-\frac{1}{\beta_0}
\ln \biggl[
\frac{1}{N_PN_T}
\sum_{\beta_i}\sum_{P_j}
\frac{Z_{0}}{Z_{ij}}
\exp\biggl(
-(\beta_i-\beta_0)U(x)
-(\beta_i P_j-\beta_0 P_0)V(x)
\biggr)
\biggr].
\end{align}
}
In this way, multiple pressure and temperature conditions can be sampled simultaneously. At the end of the simulation, observables at arbitrary thermodynamic conditions can be recovered through reweighting:
{\small
\begin{equation}
\langle O \rangle_{P,\beta}
=
\frac{
\sum_i w_i^{P,\beta} O(x_i)
}{
\sum_i w_i^{P,\beta}
}.
\end{equation}
}
The weights associated with each sampled configuration are computed as
{\small
\begin{equation}
\begin{split}
w_i^{P,\beta}
=
\exp\biggl[
&(\beta_0-\beta)U(x_i)
+(\beta_0 P_0-\beta P)V(x_i)
+\beta_0 W(x_i)
\biggr].
\end{split}
\end{equation}
}

\subsection{Studying relaxation towards equilibrium}

We assume the long-time behavior of the relaxation from an initial probability distribution towards equilibrium can be modeled by a Langevin equation. For a system of N atoms of mass ${m_i}$ and positions $\mathbf{R} = (\mathbf{R_1} \dots \mathbf{R_N}$), at temperature $T$ with friction parameter $\gamma$ this is given by:
\begin{equation}
    \frac{d\mathbf{R}_i}{dt} = -\frac{1}{\gamma m_i} \nabla_{\mathbf{R_i}} U(\mathbf{R})) + \sqrt{\frac{2k_BT}{\gamma m_i}}\mathbf{\chi(t)}.
\end{equation}
Where $\chi$ is some Gaussian noise. Starting from an initial probability distribution $p_0(\mathbf{R})$, the system will relax towards its equilibrium probability distribution, which is the Boltzmann one given by $\pi(\mathbf{R})=e^{-\beta U(\mathbf{R})}/Z$ with $Z=\int e^{-\beta U(\mathbf{R})}d\mathbf{R}$ the partition function.

Instead of tracking the temporal evolution of individual atomic positions, we adopt a broader, more general approach by computing the time evolution of the associated probability distribution, $p_t(\mathbf{R})$, governed by the Fokker-Planck equation. To ease the task of solving this equation, instead of directly computing the time evolution of the probability distribution, we compute that of its ratio with the Boltzmann distribution: $u_t=p_t/\pi$. The Backward Kolmogorov equation gives the time evolution:

\begin{equation}
    \frac{\partial u_t}{\partial t}(\state) = -\frac{1}{\gamma}\sum_i^N \frac{1}{m_i}\frac{\partial u_t(\state)}{\partial r_i} \frac{\partial U(\mathbf{R})}{\partial r_i} + \frac{1}{\beta \gamma } \sum_i^N \frac{1}{m_i}\frac{\partial^2 u_t(\state)}{\partial r_i^2}.
    \label{eq:kolmogorov}
\end{equation}

This can be written in an operator form:

\begin{equation}
    \frac{\partial u_t}{\partial t}(\state) = -\mathcal{L}u_t
\end{equation}
where the action of $\GE$ on a twice differentiable function $f$ is:
\begin{equation}
    \GE f (\state) = \frac{1}{\gamma}\sum_i^N  \frac{1}{m_i}\frac{\partial f(\state)}{\partial r_i} \frac{\partial U(\mathbf{R})}{\partial r_i}  - \frac{1}{\beta} \sum_i^N \frac{1}{\gamma m_i}\frac{\partial^2 f(\state)}{\partial r_i^2}.
\end{equation}

Finally, we also recall that the matrix elements of $\GE$ between   two functions $\phi(\textbf{R})$ and $\psi(\textbf{R})$ can be computed  as
\begin{equation}
 \braket{\psi |\GE\vert \phi} = \int \frac{e^{-\beta U(\textbf{R})}}{Z} \psi(\textbf{R})^* \mathcal{L} \phi(\textbf{R}) d\textbf{R} = \frac{1}{\beta\gamma}\int \frac{e^{-\beta U(\textbf{R})}}{ Z} \nabla_{\textbf{u}} \psi(\textbf{R})^{*}\nabla_{\textbf{u}}\phi(\textbf{R}) d\textbf{R}
\end{equation}

Where $\nabla_{\textbf{u}}$ represents mass weighted gradients. Since everything is defined up to the multiplicative factor $\frac{1}{\gamma}$, we chose to set $\gamma=1 ps^{-1}$. 
Here we choose to express our variational ansatz for the eigenfunctions $\psi_i(x)$ as a linear combination of expressive molecular descriptors $\phi_j(x)$.  
\begin{equation}
    \psi_i(x) = \sum_j c_{ij} \phi_j(x)= \mathbf{c_i}^T\mathbf{\phi}(x)
\end{equation}
where $\mathbf{c_i}$ is a vector containing the variational parameters for eigenfunction $i$. To learn the resolvent operator, we introduce a new scalar product:
\begin{equation}
\langle \phi_i, \phi_j\rangle_\eta = \langle \phi_i, (I+\mathcal{L}/\eta)\phi_j\rangle
\end{equation}

We now have all the tools to solve the eigenvalue problem: 
\begin{equation}
    (I+\mathcal{L}/\eta)^{-1} \psi_i(x) = \frac{1}{1+\lambda_i/\eta}\psi_i(x)
\end{equation}
using the scalar product we defined, after some algebra $\mathbf{c_i}$ are given by solving the following generalized eigenvalue problem:
\begin{equation}
    SC_i= \frac{1}{1+\lambda_i/\eta} WC_i
\end{equation}
with $S_{ij}= \langle \phi_i, \phi_j\rangle$ and $W_{ij} = S_{ij} + \frac{1}{\beta \gamma \eta}\langle \nabla_{\textbf{u}} \phi_i, \nabla_\textbf{u}\phi_j\rangle $. It is to be noted that the computation of these matrices only involves averages with respect to the Boltzmann distribution. 

Since in practice $W$ is usually ill-conditioned, due to the high number of features, one typically adds regularization, which, together with the choice of $\eta$, leads to strong statistical guarantees \cite{kostic_learning_2024, kostic_langevin-informed_2026}.

In all this work, we use the smooth overlap of atomic positions (SOAP) power spectrum descriptors for the $\phi_i(x)$. In order to reduce the number of descriptors, we average each SOAP feature over all the atoms. They provide a very general way of describing the atomic environment while respecting all the invariances of the system. This leads to 250 features in our ansatz.

Finally, once the slow modes of the dynamics are learned, we can evaluate the expectation value of an observable $\langle O\rangle_t$ at a given time using $u_t(x)$:
\begin{equation}
    \langle O\rangle_t = \int O(x)p_t(x)dx = \int O(x) u_t(x)p_{eq}(x)dx
\end{equation}
And thus, everything can be expressed in terms of averages with respect to the Boltzmann distribution:
\begin{equation}
    \langle O\rangle_t = \sum_i \langle\psi_i, O\rangle e^{-\lambda_it}\langle \psi_i, u_0\rangle
\end{equation}
\subsection{Computing $u_0$}
We first prepare an initial distribution of the system in the liquid state, which follows the local Boltzmann distribution; this can be written:
\begin{equation}
    \nonumber
    p^L_0(\state)= \dfrac{e^{ - \beta U({\state})}} {\int_{\state \in L} e^{-\beta U(\state)}d\state} \chi_L(\state) = \dfrac{e^{ - \beta U({\state})}} {Z_L} \chi_L(\state)
\end{equation}
where $\chi_L(\state) $ is the indicator function of the liquid state (\textit{i.e.} $\chi_L(\state)=1 $ when $\state \in L$ and 0 everywhere else). 
This  leads  to the initial $u_0^L(\state)=\frac{Z}{Z_L}\chi_L(\state)$. The ratio $\frac{Z}{Z_L}$ can be obtained by reweighting, while we characterized the liquid configurations as the configurations having less than $10\%$ solid-like atoms using the polyhedral template matching algorithm implemented in ovito. 
\subsection{Finite size scaling}
Finally, we can look at the evolution of the melting temperature with respect to the inverse of the system size. We find that for sufficiently large system sizes, the melting temperature is linearly related to the inverse of the system size. This means that taking the origin point gives the thermodynamic limit.
\begin{figure}
    \centering
    \includegraphics[width=0.5\linewidth]{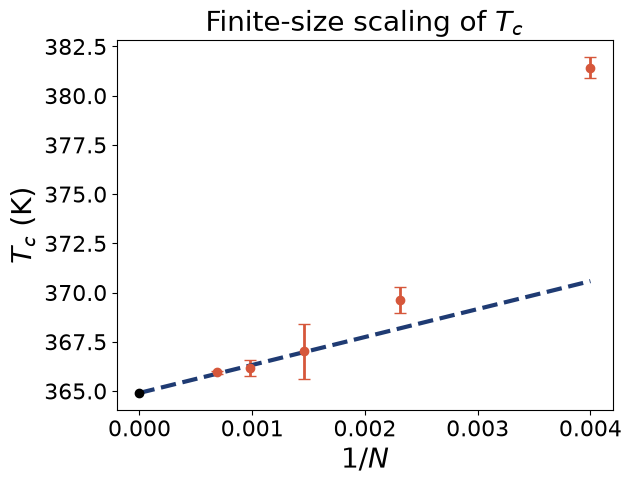}
    \caption {Finite-size scaling of the melting temperature}
    \label{fig:placeholder}
\end{figure}

\subsection{Simulation setup}
We performed all the simulations with LAMMPS patched with PLUMED 2.10. For all the simulations performed, we used the embedded atoms potential for sodium. In order to control the temperature at 400 K, we used a velocity rescaling thermostat with a relaxation time of 0.1ps, while the isotropic version of the Parrinello-Rahman barostat was used for the pressure at 0.5 GPa with a relaxation time of 1ps. The OPES simulations were run using multiple walkers sharing the same bias. To compute the structure factors, we used the FREUD analysis library \cite{ramasubramani_freud_2020}, and to compute the SOAP descriptors, we used the featomic library \cite{bigi_metatensor_2026}. The simulations were $200ns$ per walker, with a timestep of $1fs$. For the SOAP descriptors, we used a cutoff of $5.2\AA$ and $n=l=6$. We used $\eta=0.05$, regularization of $10^{-4}$ in the $W$ matrix. The central curves show the mean of the predictions obtained separately from two walkers. Shaded regions indicate the mean ± half the absolute difference between these predictions.

\bibliographystyle{unsrt}
\bibliography{references}